\documentclass[conference,9pt]{IEEEtran}
\IEEEoverridecommandlockouts
\usepackage{amsmath,amssymb,graphicx}
\usepackage{url}

\usepackage{xcolor}
\usepackage{booktabs}
\usepackage{multirow}
\usepackage{array}
\usepackage{xcolor}
\usepackage{colortbl}
\definecolor{SThead}{HTML}{E8EEF5}
\definecolor{STgroup}{HTML}{F0F3F6}
\definecolor{STink}{HTML}{233B53}
\definecolor{STgreenbg}{HTML}{E7F3EA}
\definecolor{STgreenfg}{HTML}{18613B}
\definecolor{STredbg}{HTML}{FBE9E7}
\definecolor{STredfg}{HTML}{9E302B}
\definecolor{STneutral}{HTML}{69717A}
\newlength{\STtablewidth}
\providecommand{\STgood}[1]{\cellcolor{STgreenbg}\textcolor{STgreenfg}{#1}}
\providecommand{\STbad}[1]{\cellcolor{STredbg}\textcolor{STredfg}{#1}}
\providecommand{\STna}{\textcolor{STneutral}{\textemdash}}

\providecommand{\STwhite}[1]{\cellcolor{white}\textcolor{black}{#1}}

\makeatletter
\@ifclassloaded{IEEEtran}{%
  \RequirePackage{etoolbox}%
  \AtBeginDocument{\patchcmd{\@makecaption}{\\}{:\ }{}{}%
  }%
}{%
  \@ifclassloaded{acmart}{}{%
    \RequirePackage{caption}%
    \captionsetup[table]{name=TABLE,labelsep=colon,format=plain,
      justification=centering,singlelinecheck=false,skip=3pt}%
  }%
}
\makeatother

\usepackage{pifont}
\usepackage{array}
\usepackage{booktabs}
\usepackage{tabularx}
\usepackage{graphicx}
\usepackage{multirow}
\usepackage{threeparttable}
\usepackage{etoolbox}
\usepackage[hidelinks]{hyperref}
\makeatletter
\patchcmd{\@makecaption}
  {\normalfont\footnotesize\scshape #2}
  {\normalfont\footnotesize #2}
  {}{}
\makeatother

\usepackage{caption}

\renewcommand{\footnoterule}{%
  \kern -3pt
  \hrule width 0.4\columnwidth
  \kern 2.6pt
}

\begin{document}

\long\def\@makefntext#1{%
  \parindent 0pt
  \noindent
  \hbox to 1.5em{\@makefnmark\hfil}#1%
}

\makeatother
\title{\vspace{-0.3in}
STAR-3D: AI-A\underline{s}sisted Discovery of
Pos\underline{t}-Detailed-Placement Cell
\underline{R}eassignment Algorithms for \underline{3D} ICs}


\author{
\IEEEauthorblockN{
Wenkai Li$^{\dagger}$, Wenji Fang$^{\dagger}$, Yugao Zhu,
Yuchao Wu, Ziyan Guo, Mengming Li, Zhiyao Xie$^{*}$
}
\IEEEauthorblockA{
Hong Kong University of Science and Technology\\
\{wlidm, wfang838, yzhuel, ywu092, zguoby, mengming.li\}@connect.ust.hk,
eezhiyao@ust.hk
}
\thanks{$^{\dagger}$Equal contribution.
$^{*}$Corresponding author.}
}

\IEEEoverridecommandlockouts
\IEEEaftertitletext{\vspace{-0.4in}}

\maketitle
\begin{abstract}

In 3D IC physical designs, cells are assigned to dies before accurate wire geometry and routing parasitics become available. Such early assignments can lead to suboptimal timing. More critically, prior works don't consider these assignments after detailed placement, preventing later cross-die corrections. 
To address this, we present STAR-3D, a fully open-source framework that extends 3D IC timing optimization through cell reassignment after detailed placement. Offline AI-assisted discovery produces reusable search rules that execute without runtime LLM calls.  
Using only five Open3DBench~\cite{shi2026open3dbench} designs for offline AI-assisted development, STAR-3D discovers transferable rules combining coordinated driver–receiver moves, routing feedback, and critical-path coverage, while decoupling move generation from flow-specific physical realization to ensure portability across designs and flows. Across 12 Open3DBench~\cite{shi2026open3dbench} and 42 TaiWei~\cite{jiang2026rosetta} implementations, STAR-3D achieves average worst negative slack and total negative slack improvements of 28.64\%/32.15\% and 13.30\%/14.52\%, respectively, over timing-optimized baselines, with mean area and power overheads below 0.2\%.

\end{abstract}

\section{Introduction}
\label{sec:introduction}

Three-dimensional integrated circuits (3D ICs) offer significant performance and density advantages~\cite{davis2005demystifying,knechtel2017largescale}, but their timing strongly depends on cell-to-die assignments. These assignments affect driver loads, inter-die connections, and routing congestion. However, open-source 3D physical-design flows remain limited.
Recent frameworks \textit{Open3Dbench}~\cite{shi2026open3dbench} and \textit{TaiWei}~\cite{jiang2026rosetta} extend the 2D OpenROAD~\cite{ajayi2019openroad} to support 3D physical design. In these flows, \textbf{tier assignments are determined during early partitioning or global placement (GP) and remain fixed during post-placement timing optimization.} This restriction is particularly problematic because accurate wire geometry and routing parasitics are unavailable before detailed routing (DRT). As physical implementation progresses, new timing bottlenecks may emerge that were not apparent during placement. \textbf{However, conventional 2D timing optimization~\cite{van1990buffer,hu2012sensitivity} can only refine cells within their assigned dies, leaving potential cross-die timing improvements unexplored.}

Prior studies have explored cross-die optimization algorithms for 3D ICs~\cite{lu2016eplace3d,panth2017shrunk2d,ku2018compact2d}, \textbf{but mainly before the post-detailed placement (DP) stage.} Analytical placers, such as bistratal placement \cite{liao2023bistratal} and IDDA-3D \cite{yang2026idda}, jointly optimize cell locations and tier assignments during global placement. 
Pin-3D~\cite{pentapati2020pin3d} supports cross-tier ECO modifications, but its ECO algorithm focuses on register sizing and threshold-voltage selection. It doesn't provide a dedicated algorithm for automatically selecting post-DP cell reassignments.
Ji et al. \cite{ji2026integrated} introduced cross-die cell moves during timing-driven detailed placement.  \textbf{Nevertheless, none of these works develops a dedicated algorithm for timing-driven cell reassignment after DP is completed. Post-DP reassignment therefore remains an important opportunity for late-stage timing optimization.}

\begin{table}[!b]
\vspace{-.2in}
\centering
\caption{Comparison of representative 3D optimization methods. \textsuperscript{*} Pin-3D supports cross-tier ECO; its
demonstrated automatic ECO adjusts register sizing and $V_{\mathrm{th}}$ rather than searching post-DP cell reassignments. DRT-based selection denotes selecting among reassignment candidates using post-routing timing, which is the most accurate.}
\label{tab:3d_optimization_comparison}
\renewcommand{\arraystretch}{1.2}
\resizebox{.5\textwidth}{!}{
\begin{tabular}{|c|c|c|c|c|c|}
\hline
\textbf{Methods} &
\begin{tabular}[c]{@{}c@{}}\textbf{Applied}\\\textbf{Stage}\end{tabular} &
\begin{tabular}[c]{@{}c@{}}\textbf{Timing}\\\textbf{Driven}\end{tabular} &
\begin{tabular}[c]{@{}c@{}}\textbf{Auto Tier}\\\textbf{Search}\end{tabular} &
\begin{tabular}[c]{@{}c@{}}\textbf{Post-DP}\\\textbf{Reassign.}\end{tabular} &
\begin{tabular}[c]{@{}c@{}}\textbf{DRT-based}\\\textbf{Selection}\end{tabular}
\\ \hline\hline

Bistratal~\cite{liao2023bistratal} &
\multirow{2}{*}{GP} &
No & Yes & No & No
\\ \cline{1-1}\cline{3-6}

IDDA-3D~\cite{yang2026idda} &
& Yes & Yes & No & No
\\ \hline

Ji et al.~\cite{ji2026integrated} &
GP+DP & Yes & Yes & No & No
\\ \hline

Pin-3D~\cite{pentapati2020pin3d} &
\begin{tabular}[c]{@{}c@{}}Post-layout\\ECO\end{tabular} &
Yes & No$^{*}$ & No & No
\\ \hline\hline

\textbf{STAR-3D} &
\textbf{Post-DP} &
\textbf{Yes} &
\textbf{Yes} &
\textbf{Yes} &
\textbf{Yes}
\\ \hline

\end{tabular}
}
\end{table}


\begin{figure}[!t]
\centering
\includegraphics[width=0.5\textwidth]{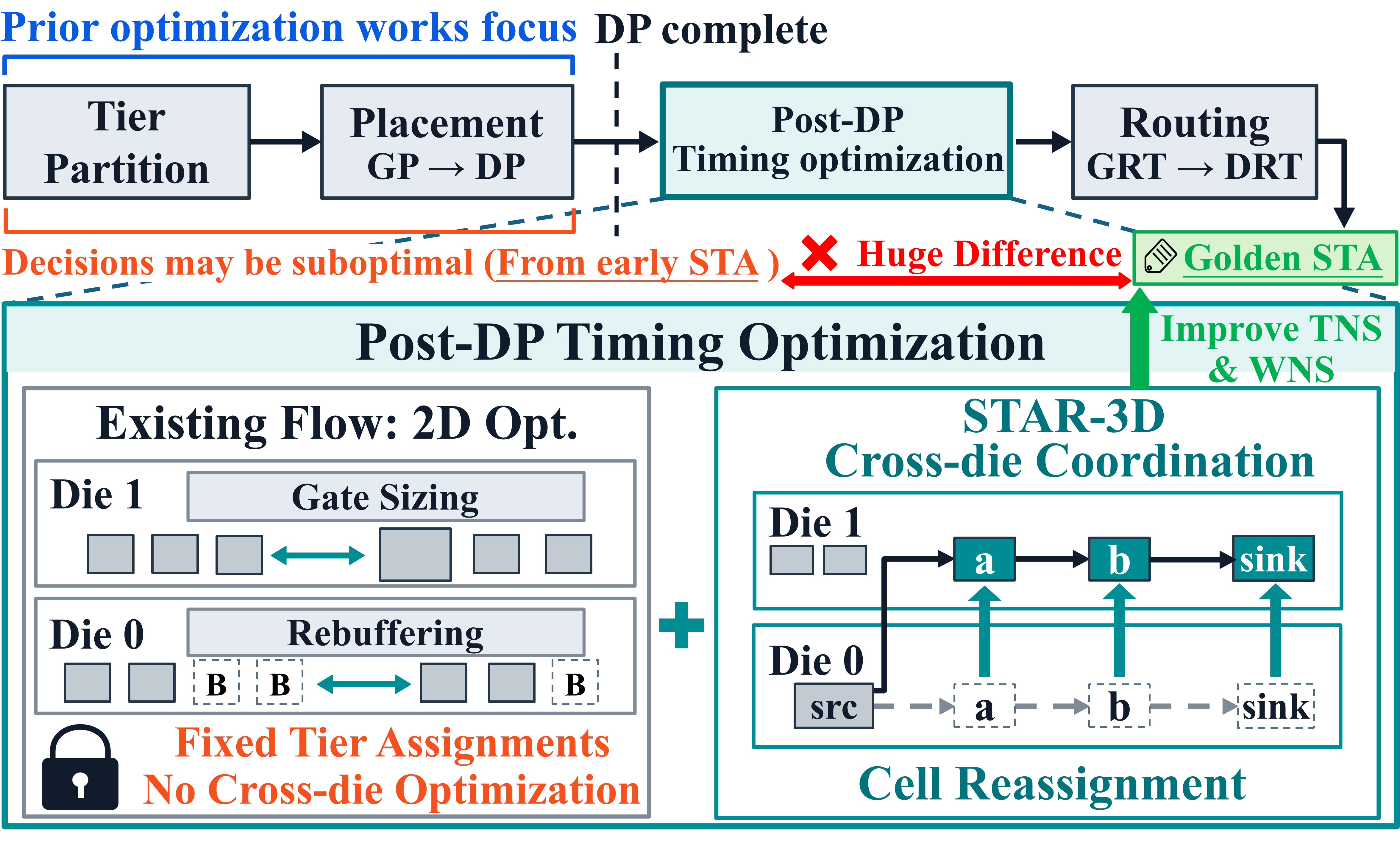}
\caption{Motivation and overview of STAR-3D in the 3D IC physical-design flow. Prior cross-die optimizations operate before detailed placement (DP) completes under inaccurate early STA, whereas conventional post-DP optimization fixes tier assignments and restricts gate sizing and rebuffering to 2D. STAR-3D enables coordinated cross-die cell reassignment after DP to improve post-routing setup WNS and TNS.}
\label{fig:flow}
\vspace{-.2in}
\end{figure}

\textbf{However, post-DP cell reassignment is a challenging problem.}
The timing benefit of moving a cell cannot be determined in isolation.
Reassigning a driver changes the electrical conditions of its receivers,
while improving one critical path may worsen others. Effective
optimization therefore requires identifying coordinated moves that
improve critical timing paths. Moreover, changing tier assignments
does not directly produce a valid physical implementation. Die capacity,
inter-die connectivity, and legalization constraints may require
additional changes that affect the final timing. Finally, evaluating
these moves is expensive. GRT provides fast but imperfect timing
estimates that can differ substantially from post-DRT results, while
performing DRT for every candidate is impractical.

To address this problem, we present \textbf{STAR-3D}, a
\textbf{fully open-source framework} for cell reassignment after DP,
as illustrated in Fig.~\ref{fig:flow}.
STAR-3D divides reassignment into three connected subproblems:
\ding{172} \textbf{Which cells to move?}
Four complementary policies identify critical cells and explore
coordinated driver--receiver moves, move interactions,
feedback-guided refinements, and shared critical-path structures.
\ding{173} \textbf{How to realize the moves?}
A flow adapter transforms proposed moves into legal physical
implementations by handling tier mapping, inter-die connections,
capacity compensation, and legalization across different 3D flows.
\ding{174} \textbf{How to evaluate efficiently?}
GRT feedback guides candidate refinement and screening, while
endpoint-diverse selection allocates the limited DRT budget to
promising, complementary candidates for final timing evaluation.


We develop STAR-3D through \textbf{offline agentic code evolution},
building on recent AI-assisted algorithm discovery and EDA
optimization~\cite{ romera2024funsearch, novikov2025alphaevolve, he2024chateda, mlcad2026contest,tang2026tapco}.
A research agent interprets physical feedback and proposes algorithmic
changes; an implementation agent converts them into executable optimizer
code. Native EDA evaluation on only five Open3DBench designs guides
successive revisions. This process links physical observations to changes
in move generation and candidate selection. The resulting standalone
optimizer applies the discovered rules to new designs without runtime
LLM calls.

Our main contributions are summarized as follows:
\begin{itemize}
\item \textbf{Broad generalization and post-DRT signoff accuracy.}
Developed on only five Open3DBench designs, STAR-3D freezes its search policies and controller before applying them unchanged to seven unseen Open3DBench designs and 42 TaiWei implementations (54 implementations total, up to $10^6$ cells across both HBT and signal-via 3D flows). By explicitly accounting for GRT-to-DRT estimation discrepancies and validating candidates through native detailed routing (DRT), parasitic extraction, and signoff STA, STAR-3D delivers reliable post-routing timing gains without per-design heuristic tuning.

\item \textbf{Electrical-coupling-aware and flow-decoupled reassignment algorithm.}
We formulate a post-DP cell reassignment framework combining four complementary policies: coordinated driver--receiver moves, multi-cell interaction probing, GRT-feedback-guided repair, and shared critical-path coverage. Separating logical move generation from flow-specific physical realization via modular adapters, while pairing fast GRT screening with endpoint-diverse DRT budget allocation, unlocks cross-die timing improvements beyond isolated cell moves.

\item \textbf{Fully open-source\footnote{\url{https://github.com/kevin333kevin/STAR_3D}} release across algorithms, datasets, results, and AI workflows.}
To ensure full reproducibility and accelerate community research in 3D IC physical design, we open-source the complete STAR-3D ecosystem—including the reassignment optimizer, cross-flow physical adapters, benchmark preparation scripts and datasets, full post-DRT evaluation results, and the end-to-end AI-assisted algorithm discovery workflow.

\item \textbf{Offline agentic AI as the ``automation of automation.''}
Rather than relying on slow, expert-limited manual heuristic tuning or costly, non-deterministic runtime LLM queries, we employ offline research and implementation agents that iteratively interpret native EDA diagnostics and evolve executable optimizer code. This closed-loop discovery yields a quadratic acceleration in algorithmic engineering while producing a solid, deterministic optimizer with zero runtime LLM overhead.
\end{itemize}

Across 12 Open3DBench and 42 TaiWei implementations, STAR-3D improves post-DRT average WNS/TNS by \textbf{28.64\%/32.15\%} and \textbf{13.30\%/14.52\%}, respectively, over corrected, timing-optimized baselines, while keeping mean area and power overheads below 0.2\% and executing with zero runtime LLM calls.

\begin{figure*}[!t]
\vspace{-.5in}
\centering
\includegraphics[width=0.99\textwidth]{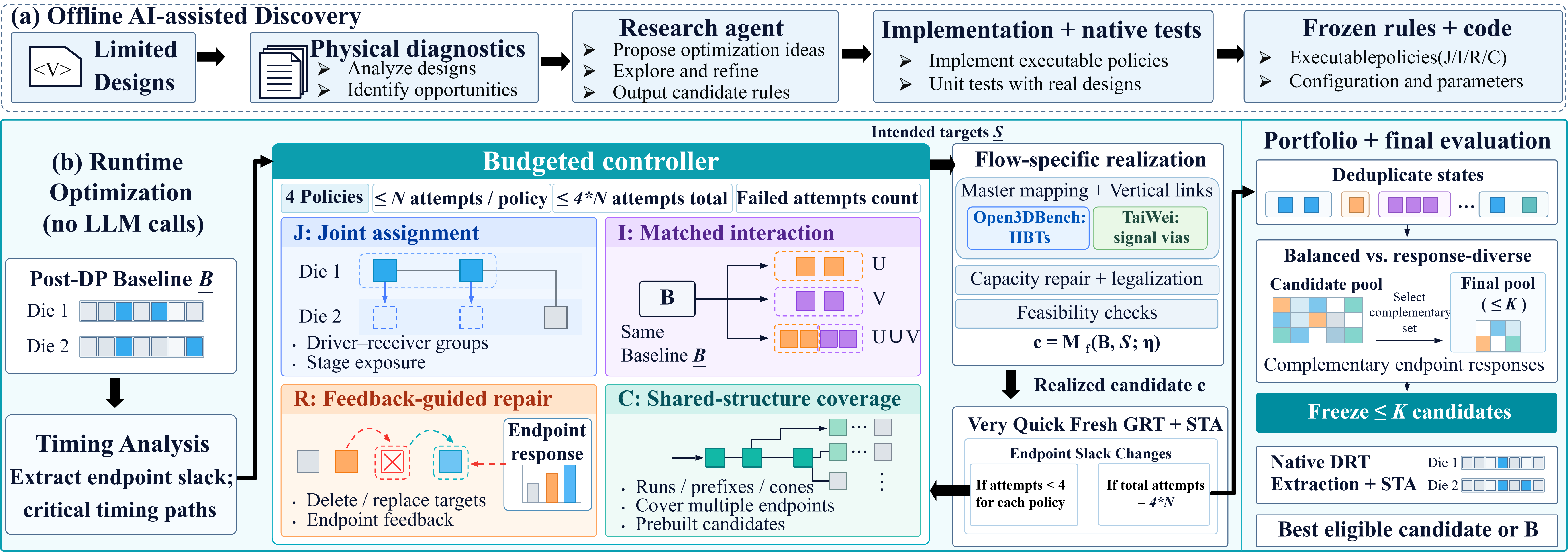} 
\caption{Overview of the STAR-3D framework. (a) Offline AI-assisted discovery: research and implementation agents iteratively analyze physical diagnostics on limited designs and validate candidate rules with native EDA tools to produce frozen, executable policies. (b) Runtime optimization without LLM calls: a budgeted controller coordinates four complementary policies—joint assignment (J), matched interaction (I), feedback-guided repair (R), and shared-structure coverage (C)—while flow-specific adapters realize legal 3D candidates evaluated via fast GRT/STA before freezing up to $K$ diverse candidates for final DRT and signoff STA.}
\vspace{-.2in}
\label{fig:overview}
\end{figure*}
\section{Problem Formulation}

Post-DP cell reassignment optimizes 3D IC timing by selectively relocating standard cells across dies after detailed placement (DP) completes. 
\textbf{Given} a gate-level netlist $G = (V, E)$, a legalized post-DP baseline placement $B$ with initial tier assignments $z_B(v) \in \{0, 1\}$ for each cell $v \in V$, and physical design constraints (die capacity, placement legality, and inter-die vertical interconnect rules), the problem seeks to \textbf{output} an updated tier assignment $z(v) \in \{0, 1\}$ and its corresponding legalized 3D placement $B'$. 
Let $s_e$ denote the post-routing setup slack at endpoint $e$, with worst negative slack $W = \min(0, \min_e s_e)$ and total negative slack $T = \sum_e \min(0, s_e)$. 
The objective is to maximize setup timing gains in $W$ and $T$ relative to $B$ without regressing either metric ($W(B') \ge W(B)$ and $T(B') \ge T(B)$, with $B' = B$ as a valid fallback), under a bounded routed-evaluation budget.

\section{Method}
\label{sec:method}

\subsection{Framework Overview}
\label{subsec:m3-overview}

STAR-3D separates \emph{offline agentic algorithm discovery} from
\emph{runtime cell reassignment optimization}. Offline, research and
implementation agents evolve reusable optimizer code through native
EDA feedback. The resulting standalone algorithm is then applied to
new designs and flows (Section~\ref{subsec:m3-discovery}).

At runtime, optimization starts from a post-DP baseline $B$. Four
complementary policies generate cell moves, a flow adapter realizes
legal physical candidates, and GRT feedback guides subsequent proposals
and candidate selection. A small candidate pool then proceeds to DRT
and extracted timing analysis for final selection.
Section~\ref{subsec:m3-algorithm} presents these three operations:
move generation, physical realization, and budget-aware evaluation.
The runtime loop executes the discovered code without LLM calls.

\subsection{Agentic Code Evolution}
\label{subsec:m3-discovery}

Agentic code evolution turns physical-design observations into reusable
search rules. We develop these rules using only five Open3DBench designs.
A \emph{research agent} examines timing paths, endpoint responses,
and physical evaluation results. It relates improvements, regressions,
and failed realizations to the affected circuit structures, then
proposes changes to move generation or candidate selection.
An \emph{implementation agent} turns these proposals into revisions of
the optimizer code. Native EDA tools evaluate the resulting candidates
and return timing and feasibility results for the next research
iteration. Offline refinement uses improvements in both setup WNS and
TNS as its development criterion.

Once finalized, the policies, controller, and candidate-ranking rules
are frozen before evaluation on additional designs and flows.
The resulting standalone algorithm selects moves from each circuit's
topology and timing feedback, with flow-specific operations handled
by the adapters. It executes without runtime LLM calls.



\subsection{STAR-3D Optimization Algorithm}
\label{subsec:m3-algorithm}

This subsection describes runtime optimization in three parts:
\emph{cell move generation} selects targets through four complementary
policies; \emph{physical realization} converts proposed moves into legal
3D candidates through flow adapters; and \emph{budget-aware evaluation}
uses GRT feedback to guide search and shortlist candidates for DRT.
Extracted post-routing timing determines the final selection.

\subsubsection{Cell Move Generation: Which Cells to Move?}
\label{subsec:m3-policies}
\label{subsec:m3-coupled}
\label{subsec:m3-coverage-repair}


Each policy selects an intended move set $S$ from eligible combinational
cells in the post-DP baseline $B$.

We identify critical cells from endpoint slack and reported timing
paths. A constrained endpoint-slack vector provides WNS, TNS, and
the negative-slack magnitude (endpoint debt) $d_e=\max(0,-\widehat s_e(B))$, where $\widehat s$ denotes GRT setup
slack. A bounded report supplies cell sequences and delay increments;
64--1,024 path groups aim to cover 90\% of negative endpoint debt.
Initial move sets (seeds) include one-to-four-cell path segments and connected
neighborhoods. If all $d_e$ are zero, positive-slack paths and circuit
topology still supply seeds for joint, interaction, and refinement searches.

Four policies target complementary opportunities: joint moves coordinate
drivers and receivers; interaction testing measures combined-move
effects; refinement revises targets using GRT feedback; and coverage
targets shared critical paths. They share circuit-derived timing and
path data, the physical adapter, and the GRT interface. The four policies
contribute separate candidates to a common evaluation pool.

\textbf{Policy 1) Joint driver--receiver moves.}
An isolated move may leave a costly tier crossing unchanged. We therefore
enumerate coordinated assignments of a driver and its receivers. Each
group contains a movable driver on a reported negative-slack path and
up to seven eligible receivers; fixed-input groups contain up to eight
receivers instead. Nonempty move subsets are grouped by driver movement,
receiver-group size, and remaining crossings. Round-robin sampling retains
up to eight variants per group for proposal consideration.

Cross-die reassignment can change output loading, driver delay, and downstream slew. We rank groups $w$ using endpoint coverage and their \emph{output-stage delay share}.
Let $\mathcal P_e^*$ contain
the tied worst reported paths for endpoint $e$, with each path restricted
to ordinary data-cell arcs. Let $A_w$ contain the driver's output-stage
arcs (eligible receiver output arcs for fixed-input groups), and let
$\widehat d_a$ denote GRT cell-arc delay. We define
\begin{equation}
 \phi_e(w)=\min_{p\in\mathcal P_e^*}
 \frac{\sum_{a\in p\cap A_w}\widehat d_a}
      {\sum_{a\in p}\widehat d_a}.
 \label{eq:m3-exposure}
\end{equation}
This score measures the fraction of reported data-cell delay associated with the selected output stages.
The denominator includes immovable data stages but excludes clock, wire,
and HBT delay; unsupported paths receive no credit. Of eight selected
groups, four favor endpoint coverage, two worst-path delay share, and two
debt-weighted delay share. 
When enough joint proposals are available, the first three attempts are reserved for this family, using endpoint coverage, worst-path delay share, and debt-weighted delay share as the respective priorities, while any remaining attempts (up to $N$) follow the ordinary scheduler and may select additional joint proposals.


\textbf{Policy 2) Move interaction testing.}
Two moves may improve timing more together than separately. For adjacent
path blocks $U$ and $V$ of up to two and three cells, respectively, we
realize $c_U$, $c_V$, and $c_{U\cup V}$ independently from $B$. For an
endpoint observed in all three candidates, we compute the diagnostic contrast
\begin{equation}
 I_e=\widehat s_e(c_{U\cup V})-\widehat s_e(c_U)
     -\widehat s_e(c_V)+\widehat s_e(B).
 \label{eq:m3-interaction}
\end{equation}
Positive $I_e$ indicates more-than-additive slack improvement, including
capacity repair and legalization effects. 

Three attempts are reserved for one triplet in the fixed order $U$, $V$, and $U\cup V$, giving the joint move a dedicated evaluation opportunity. Any remaining attempts (up to $N$) select from compatible extensions generated before GRT by combining members of different pairs.
Selection uses the measured endpoint response available from one parent of each extension.

For each extension, we identify associated endpoints with negative baseline slack that the measured parent has not improved. Extensions are prioritized by greater total baseline debt over these endpoints, then more such endpoints, and then greater total observed slack regression. A fixed candidate ID breaks ties. If no supported extension is available, the remaining attempt uses a generic proposal.



\textbf{Policy 3) Feedback-guided move refinement.} GRT may expose endpoint regressions or unresolved violations after a move. 
Within the $N$-attempt budget, two independent trajectories iteratively evaluate a seed followed by adaptive refinements. Each trajectory selects its parent from a WNS/TNS Pareto archive of its own previously completed candidates with valid physical implementations and valid GRT/STA evaluations.
For parent $c$, let $d'_e=\max(0,-\widehat s_e(c))$. Recovered, added, and
remaining endpoint debt relative to $B$ are
\begin{equation}
 R_e=(d_e-d'_e)_+,\qquad A_e=(d'_e-d_e)_+,\qquad M_e=d'_e.
 \label{eq:m3-repair}
\end{equation}
Reported parent-path incidence connects responses to cells. When added endpoint debt is observed, refinement prioritizes deletion of targets linked to that debt or weak recovery; otherwise, it attempts replacement. Replacement ranks cells on unresolved or regressed paths by
$H(v)=\sum_{e\in\mathcal I(v)}(2A_e+M_e)$, where $\mathcal I(v)$ is the set
of endpoints linked to $v$ by parent-path incidence. Each edit adds or
removes at most three intended targets. When no valid parent or effective edit is available, a bounded alternative proposal is used.
Each candidate is rebuilt from $B$ with fresh capacity compensation and legalization.



\textbf{Policy 4) Shared critical-path coverage.}
Some timing bottlenecks affect many endpoints, beyond the reach of a small local group. Coverage therefore builds larger cumulative moves from common same-tier path segments (runs), extended path prefixes, ordinary prefixes, and shared logic cones, in that order. 
Common-run candidates consider alignment toward both the upper and bottom dies, with four cumulative sizes per direction. Prefix moves follow the die of the successor run.
When runs and prefixes are unavailable, shared-cone search greedily selects cells covering the most uncovered near-critical endpoints. A cell covers an endpoint only if it appears on every reported alternative. 
Selected cone cells move to their opposite-die paired masters, allowing both movement directions within one candidate.
Short shared trunks yield up to eight cumulative moves. Coverage fixes its candidate list before GRT evaluation.



\subsubsection{Physical Realization: How to Realize the Moves?}
\label{subsec:m3-framework}


A post-DP tier change affects more than the moved cell. It may require
new inter-die connections, exceed die capacity, or displace neighboring
cells during legalization. We therefore distinguish an
\emph{intended move set} from its \emph{realized candidate}. Starting from
the post-DP baseline $B$, a policy selects a set $S$ of combinational
standard cells with supported signal connections. 
Clock tree and macros retain their die, master, position, and orientation. Their timing paths guide the reassignment of neighboring combinational logic. Both intended targets and donors are restricted to eligible combinational cells.
The flow adapter produces $c=\mathcal M_f(B,S;\eta)$, where $f$ denotes
the physical-design flow and $\eta$ specifies a capacity and placement
alternative. Timing evaluation uses the fully realized candidate $c$.


To realize $S$, the adapter maps moved cells to compatible masters and updates affected connectivity. 
If a move would exceed die capacity, a bounded donor search may add compensating moves $D$. The complete tier-change map covers $\mathcal T=S\cup D$, with $S\cap D=\emptyset$.
Small move sets use local row legalization or a limited search over cell positions and orientations; larger shared-path moves use native die-by-die legalization. 
Legalization may also adjust the positions and orientations of other combinational cells within their original dies.
Each candidate is rebuilt independently from $B$ and checked for connectivity, overlap, utilization, and displacement. Its measured timing therefore includes any changes caused by capacity repair and legalization, in addition to the intended moves.

To support different flows, the flow adapter abstracts flow-specific 3D interconnect representations and enables a unified search algorithm.
Open3DBench~\cite{shi2026open3dbench} updates explicit HBTs and split
nets. TaiWei~\cite{jiang2026rosetta} preserves signal-net connections and uses vias for
vertical links. Both adapters map compatible masters and interpret their
native timing reports. TaiWei also supports receiver-only moves driven by
fixed primary inputs.


\subsubsection{Budget-Aware Evaluation: How to Evaluate Efficiently?}
\label{subsec:m3-controller}
\label{subsec:m3-selection}


The controller runs the four policies in parallel, interleaving move
generation, physical realization, and GRT evaluation under a fixed
budget. Each policy can dispatch $N$ proposals. The adaptive policies
use their own completed GRT results to guide subsequent proposals. 
Every dispatched proposal consumes a slot, including construction failures, native-tool failures, and duplicates; unused slots are not reassigned.
The GRT search uses at most $4N$ attempts in total.


To find a high-quality final implementation under GRT ranking uncertainty, we allocate the limited DRT budget across distinct endpoint-response patterns.
After deduplicating the physical states generated by the four policies, we construct two alternative pools, each containing at most $K$ candidates.
A balanced pool first selects one candidate per active policy, then allocates remaining slots by the smallest $n_k/w_k$, alternating WNS and TNS leaders. Here $n_k$ counts candidates selected from policy $k$, and $w_k$ follows a fixed rule based on baseline fanout, cross-die connectivity, and endpoint-debt distribution.
A diverse pool uses beam search to select candidates that improve different critical endpoints.

For each policy's most critical endpoints, we represent a candidate by
its normalized GRT slack changes:
\begin{equation}
 r_e(c)=\operatorname{clip}_{[-1,1]}
 \frac{\widehat s_e(c)-\widehat s_e(B)}
      {\max(|\widehat s_e(B)|,\epsilon)},\quad
 \epsilon=10^{-12}\,\mathrm{ns}.
 \label{eq:m3-response}
\end{equation}
The beam prioritizes low early timing risk, measured by regression and
remaining endpoint debt, followed by broader positive endpoint coverage
and distinct response patterns. 
The policy weights provide a final balancing criterion for the beam.
Weighted cosine similarity compares response vectors within each policy, while Jaccard similarity compares
improved-endpoint sets across policies. We select the pool with more
nonregressing candidates. When tied, the diverse pool is preferred if
it expands endpoint coverage, or reduces average response similarity
without increasing either mean risk measure. Early GRT regressions
reduce priority.

We freeze the chosen pool of at most $K$ candidates before native DRT, parasitic extraction, and extracted post-routing STA. Let $\mathcal C_{\mathrm{valid}}$
contain all physically valid candidates with completed routed timing
evaluations. Using the baseline-relative percentage gains $g_W$
and $g_T$, we select
\begin{equation}
 \begin{aligned}
  J(c)=g_W(c)+g_T(c),~
  c^\star&=\arg\max_{c\in\mathcal C_{\mathrm{valid}}}J(c).
 \end{aligned}
 \label{eq:m3-final-selection}
\end{equation}

\begin{table*}[!t]
\vspace{-.5in}
\centering
\caption{Routed timing and physical results on Open3DBench and TaiWei. Timing gains and power/area/DRC reductions are percentages; positive values indicate improvement. Open3DBench: Baseline is the flow before \texttt{repair\_timing}; Baseline$_{\mathrm{opt}}$ includes timing optimization. Gain$_1$(\%): Baseline $\rightarrow$ Baseline$_{\mathrm{opt}}$; Gain$_2$(\%): Baseline$_{\mathrm{opt}}$ $\rightarrow$ Ours. TaiWei timing gains compare Ours with Baseline$_{\mathrm{opt}}$.
All power, area, and DRC reductions compare Ours with Baseline$_{\mathrm{opt}}$. K$=10^3$ and M$=10^6$ (TNS values in ns).
Policies: J, joint partition; I, paired interaction; C, endpoint coloring; R, native repair.
Green indicates improvement; red indicates regression. Reduction regressions in $[-0.10\%,0)$ are uncolored.
$^{\dagger}$: Algorithm-development design.
}
\label{tab:crossflow_results}
\label{tab:open3dbench}
\label{tab:taiwei}
\begingroup
\fontsize{7.2}{8.0}\selectfont
\setlength{\tabcolsep}{2.2pt} 
\renewcommand{\arraystretch}{0.70}
\setlength{\extrarowheight}{0pt}
\begin{tabular*}{\textwidth}{@{\extracolsep{\fill}}lc|ccccc|ccccc|ccc@{}}
\toprule
\rowcolor{white}
& & \multicolumn{5}{c|}{\textbf{WNS (ns)}} & \multicolumn{5}{c|}{\textbf{TNS (ns)}} & \multicolumn{3}{c}{\textbf{Reduction (\%)}} \\
\rowcolor{white}
\multirow{-2}{*}{\textbf{Design}} & \multirow{-2}{*}{\textbf{Policy}} & \textbf{Baseline} & \textbf{Baseline$_{\mathrm{opt}}$} & \textbf{Ours} & \textbf{Gain$_1$(\%)} & \textbf{Gain$_2$(\%)} & \textbf{Baseline} & \textbf{Baseline$_{\mathrm{opt}}$} & \textbf{Ours} & \textbf{Gain$_1$(\%)} & \textbf{Gain$_2$(\%)} & \textbf{Power} & \textbf{Area} & \textbf{DRC} \\
\midrule
\textsf{aes}$^{\dagger}$ & J & -0.26 & -0.27 & -0.15 & \STbad{-5.65} & \STgood{+45.28} & -10.93 & -9.62 & -7.62 & \STgood{+11.99} & \STgood{+20.72} & \STgood{+0.01} & \STwhite{-0.01} & \STgood{+1.92} \\
\textsf{dynamic\_node}$^{\dagger}$ & I & -0.22 & -0.15 & -0.10 & \STgood{+31.17} & \STgood{+28.58} & -0.31 & -0.18 & -0.11 & \STgood{+41.46} & \STgood{+38.28} & \STwhite{-0.04} & \STwhite{-0.04} & \STgood{+0.48} \\
\textsf{ibex}$^{\dagger}$ & C & -0.11 & -0.06 & -0.04 & \STgood{+43.58} & \STgood{+33.56} & -13.46 & -4.37 & -2.97 & \STgood{+67.54} & \STgood{+32.14} & \STbad{-0.30} & \STbad{-0.12} & \STbad{-4.17} \\
\textsf{jpeg}$^{\dagger}$ & R & -0.52 & -0.41 & -0.40 & \STgood{+20.62} & \STgood{+1.99} & -210.46 & -194.88 & -193.36 & \STgood{+7.40} & \STgood{+0.78} & \STbad{-1.65} & \STbad{-0.68} & \STgood{+0.03} \\
\textsf{bp\_fe} & I & -1.14 & -0.91 & -0.90 & \STgood{+20.11} & \STgood{+1.53} & -765.78 & -464.71 & -431.64 & \STgood{+39.32} & \STgood{+7.12} & \STgood{+0.01} & \STwhite{-0.00} & \STgood{+0.49} \\
\textsf{bp\_multi} & J & -6.29 & -6.25 & -6.25 & \STgood{+0.71} & \STbad{-0.02} & -10.04K & -9.30K & -9.14K & \STgood{+7.36} & \STgood{+1.74} & \STwhite{-0.00} & \STwhite{-0.00} & \STgood{+0.12} \\
\textsf{swerv} & C & -1.01 & -1.01 & -0.88 & \STbad{-0.08} & \STgood{+12.59} & -386.90 & -386.90 & -384.87 & \STgood{+0.00} & \STgood{+0.52} & \STwhite{-0.01} & \STwhite{-0.05} & \STbad{-0.14} \\
\textsf{swerv\_wrapper}$^{\dagger}$ & R & -1.57 & -1.26 & -1.05 & \STgood{+19.75} & \STgood{+16.85} & -1.48K & -1.12K & -930.02 & \STgood{+24.40} & \STgood{+16.60} & \STwhite{-0.02} & \STwhite{-0.00} & \STbad{-1.83} \\
\textsf{ariane133} & C & -0.99 & -0.25 & 0.00 & \STgood{+74.74} & \STgood{+100.00} & -1.77K & -154.15 & 0.00 & \STgood{+91.30} & \STgood{+100.00} & \STwhite{-0.02} & \STwhite{-0.01} & \STgood{+0.28} \\
\textsf{ariane136} & R & -1.22 & -1.00 & -0.97 & \STgood{+18.05} & \STgood{+3.22} & -2.83K & -2.25K & -2.13K & \STgood{+20.52} & \STgood{+5.12} & \STgood{+0.01} & \STwhite{-0.00} & \STbad{-0.43} \\
\textsf{bp} & R & -4.87 & -4.82 & -4.82 & \STgood{+1.07} & \STgood{+0.04} & -773.33 & -104.31 & -38.84 & \STgood{+86.51} & \STgood{+62.76} & \STgood{+0.00} & \STwhite{-0.00} & \STbad{-0.18} \\
\textsf{bp\_be} & C & -0.40 & -0.09 & 0.00 & \STgood{+77.23} & \STgood{+100.00} & -27.04 & -4.29 & 0.00 & \STgood{+84.13} & \STgood{+100.00} & \STwhite{-0.03} & \STwhite{-0.02} & \STbad{-0.67} \\
\midrule
\rowcolor{white}
\textbf{O3DB Average (12 designs)} & \STna & \STna & \STna & \STna & \STgood{+25.11} & \STgood{+28.64} & \STna & \STna & \STna & \STgood{+40.16} & \STgood{+32.15} & \STbad{-0.17} & \STwhite{-0.08} & \STbad{-0.34} \\
\bottomrule
\vspace{-.1in}
\end{tabular*}
\par\vspace{7pt}
\setlength{\tabcolsep}{3.0pt} 
\begin{tabular*}{\textwidth}{@{\extracolsep{\fill}}lc|ccc|ccc|ccc@{}}
\toprule
\rowcolor{white}
& & \multicolumn{3}{c|}{\textbf{WNS (ns)}} & \multicolumn{3}{c|}{\textbf{TNS (ns)}} & \multicolumn{3}{c}{\textbf{Reduction (\%)}} \\
\rowcolor{white}
\multirow{-2}{*}{\textbf{Design}} & \multirow{-2}{*}{\textbf{Policy}} & \textbf{Baseline$_{\mathrm{opt}}$} & \textbf{Ours} & \textbf{Gain (\%)} & \textbf{Baseline$_{\mathrm{opt}}$} & \textbf{Ours} & \textbf{Gain (\%)} & \textbf{Power} & \textbf{Area} & \textbf{DRC} \\
\midrule
\textsf{aes} & R & -0.07 & -0.05 & \STgood{+22.93} & -2.25 & -1.46 & \STgood{+34.98} & \STwhite{-0.01} & \STwhite{0.00} & \STgood{+0.11} \\
\textsf{dynamic\_node} & J & -0.24 & -0.22 & \STgood{+7.52} & -37.51 & -37.13 & \STgood{+1.00} & \STwhite{-0.00} & \STwhite{0.00} & \STbad{-0.64} \\
\textsf{ibex} & C & -4.66 & -3.34 & \STgood{+28.22} & -6.05K & -4.39K & \STgood{+27.50} & \STbad{-0.47} & \STwhite{0.00} & \STgood{+1.11} \\
\textsf{jpeg} & I & -25.08 & -17.80 & \STgood{+29.03} & -74.55K & -48.00K & \STgood{+35.61} & \STgood{+2.61} & \STwhite{0.00} & \STbad{-0.48} \\
\textsf{bp\_fe} & C & -3.51 & -3.25 & \STgood{+7.65} & -6.18K & -5.83K & \STgood{+5.70} & \STgood{+0.06} & \STwhite{0.00} & \STgood{+0.54} \\
\textsf{bp\_multi} & R & -53.24 & -53.31 & \STbad{-0.14} & -259.83K & -263.69K & \STbad{-1.49} & \STwhite{-0.07} & \STwhite{0.00} & \STgood{+0.33} \\
\textsf{swerv} & R & -0.70 & -0.66 & \STgood{+5.33} & -470.53 & -455.93 & \STgood{+3.10} & \STwhite{-0.01} & \STwhite{0.00} & \STwhite{-0.04} \\
\textsf{swerv\_wrapper} & J & -0.54 & -0.53 & \STgood{+2.06} & -689.91 & -715.89 & \STbad{-3.77} & \STwhite{-0.00} & \STwhite{0.00} & \STbad{-0.93} \\
\textsf{ariane133} & J & -135.87 & -139.38 & \STbad{-2.58} & -2.24M & -2.12M & \STgood{+5.71} & \STgood{+0.05} & \STwhite{0.00} & \STgood{+0.02} \\
\textsf{ariane136} & R & -383.72 & -217.84 & \STgood{+43.23} & -5.47M & -3.27M & \STgood{+40.23} & \STgood{+0.07} & \STwhite{0.00} & \STbad{-0.62} \\
\textsf{bp} & I & -16.85 & -16.31 & \STgood{+3.16} & -121.31K & -117.58K & \STgood{+3.07} & \STgood{+0.03} & \STwhite{0.00} & \STgood{+0.12} \\
\textsf{bp\_be} & J & -0.61 & -0.57 & \STgood{+5.42} & -204.23 & -203.54 & \STgood{+0.34} & \STwhite{-0.01} & \STwhite{0.00} & \STbad{-0.31} \\
\textsf{mediumboom} & J & -10.50 & -10.11 & \STgood{+3.78} & -53.88K & -53.39K & \STgood{+0.90} & \STwhite{-0.01} & \STwhite{0.00} & \STbad{-0.36} \\
\textsf{fpu} & J & -2.48 & -2.46 & \STgood{+0.45} & -3.41K & -3.43K & \STbad{-0.56} & \STwhite{-0.01} & \STwhite{0.00} & \STbad{-1.13} \\
\textsf{sha3rocket} & I & -0.75 & -0.75 & \STbad{-0.15} & -1.42K & -1.41K & \STgood{+0.53} & \STgood{+0.06} & \STwhite{0.00} & \STgood{+0.33} \\
\textsf{smallboom} & C & -2.46 & -2.45 & \STgood{+0.21} & -16.02K & -16.12K & \STbad{-0.66} & \STgood{+0.01} & \STwhite{0.00} & \STgood{+0.14} \\
\textsf{gran\_10} & J & -40.59 & -40.53 & \STgood{+0.16} & -2.38K & -2.38K & \STgood{+0.09} & \STgood{+0.07} & \STwhite{0.00} & \STgood{+0.45} \\
\textsf{gran\_16} & J & -50.34 & -50.32 & \STgood{+0.03} & -3.42K & -3.42K & \STgood{+0.08} & \STgood{+0.06} & \STwhite{0.00} & \STwhite{-0.06} \\
\textsf{gran\_17} & I & -89.23 & -89.21 & \STgood{+0.02} & -20.39K & -20.38K & \STgood{+0.01} & \STgood{+0.03} & \STwhite{0.00} & \STgood{+0.52} \\
\textsf{gran\_19} & I & -95.01 & -95.03 & \STbad{-0.02} & -6.66K & -6.65K & \STgood{+0.11} & \STgood{+0.08} & \STwhite{0.00} & \STgood{+0.36} \\
\textsf{gran\_21} & J & -71.77 & -71.76 & \STgood{+0.02} & -107.61 & -107.56 & \STgood{+0.04} & \STgood{+0.01} & \STwhite{0.00} & \STbad{-0.21} \\
\textsf{gran\_8} & R & -58.48 & -58.47 & \STgood{+0.01} & -23.43K & -23.42K & \STgood{+0.01} & \STgood{+0.08} & \STwhite{0.00} & \STgood{+0.36} \\
\textsf{nvdla\_cacc} & J & -5.31 & -4.87 & \STgood{+8.25} & -5.04K & -4.76K & \STgood{+5.50} & \STgood{+0.08} & \STwhite{0.00} & \STbad{-0.23} \\
\textsf{des\_perf\_opt} & I & -13.20 & -9.61 & \STgood{+27.15} & -17.81K & -13.12K & \STgood{+26.35} & \STbad{-0.89} & \STwhite{0.00} & \STgood{+0.27} \\
\textsf{ethernet} & J & -0.75 & -0.71 & \STgood{+5.02} & -165.36 & -157.13 & \STgood{+4.97} & \STwhite{-0.01} & \STwhite{0.00} & \STbad{-0.49} \\
\textsf{wb\_conmax} & R & -0.45 & -0.43 & \STgood{+4.82} & -369.59 & -373.19 & \STbad{-0.97} & \STgood{+0.06} & \STwhite{0.00} & \STgood{+0.08} \\
\textsf{loopbackniclargeboom} & J & -0.37 & -0.36 & \STgood{+1.04} & -645.67 & -652.62 & \STbad{-1.08} & \STwhite{-0.01} & \STwhite{0.00} & \STgood{+1.15} \\
\textsf{vga\_lcd} & C & -0.94 & -0.84 & \STgood{+10.89} & -209.28 & -192.81 & \STgood{+7.87} & \STgood{+0.08} & \STwhite{0.00} & \STgood{+0.11} \\
\textsf{pci} & R & -1.95 & -0.84 & \STgood{+56.85} & -620.06 & -228.46 & \STgood{+63.15} & \STgood{+0.39} & \STwhite{0.00} & \STgood{+0.51} \\
\textsf{mem\_ctrl} & R & -0.09 & -0.08 & \STgood{+1.48} & -3.16 & -2.40 & \STgood{+24.22} & \STgood{+0.05} & \STwhite{0.00} & \STgood{+2.93} \\
\textsf{sodor5stage} & J & -0.85 & -0.81 & \STgood{+4.91} & -32.38 & -30.59 & \STgood{+5.50} & \STwhite{-0.06} & \STwhite{0.00} & \STbad{-0.45} \\
\textsf{vexriscvfullnommunocache} & I & -0.47 & -0.46 & \STgood{+1.16} & -55.06 & -55.12 & \STbad{-0.12} & \STwhite{-0.03} & \STwhite{0.00} & \STgood{+0.56} \\
\textsf{nvdla\_rubik} & R & -11.45 & -7.70 & \STgood{+32.78} & -20.36K & -12.24K & \STgood{+39.90} & \STgood{+0.58} & \STwhite{0.00} & \STgood{+0.36} \\
\textsf{systemcaes} & C & -0.60 & -0.12 & \STgood{+79.54} & -195.04 & -10.80 & \STgood{+94.46} & \STgood{+0.30} & \STwhite{0.00} & \STbad{-2.11} \\
\textsf{usb\_funct} & R & -1.07 & -0.03 & \STgood{+97.17} & -9.12 & -0.22 & \STgood{+97.61} & \STgood{+2.99} & \STwhite{0.00} & \STgood{+0.41} \\
\textsf{rocket} & C & -1.46 & -1.48 & \STbad{-1.00} & -1.01K & -1.01K & \STgood{+0.76} & \STwhite{-0.10} & \STwhite{0.00} & \STgood{+0.58} \\
\textsf{nvdla\_bdma} & R & -0.16 & -0.05 & \STgood{+66.36} & -28.60 & -4.52 & \STgood{+84.21} & \STgood{+0.12} & \STwhite{0.00} & \STbad{-0.87} \\
\textsf{rv32rocket} & I & -1.24 & -1.23 & \STgood{+0.19} & -684.04 & -677.66 & \STgood{+0.93} & \STbad{-0.30} & \STwhite{0.00} & \STgood{+0.30} \\
\textsf{des\_area\_opt} & J & -0.18 & -0.18 & \STgood{+2.24} & -4.95 & -4.91 & \STgood{+0.77} & \STwhite{-0.03} & \STwhite{0.00} & \STgood{+2.28} \\
\textsf{tv80} & C & -0.22 & -0.22 & \STgood{+2.44} & -34.82 & -34.11 & \STgood{+2.04} & \STgood{+0.06} & \STwhite{0.00} & \STbad{-1.23} \\
\textsf{sodorucode} & R & -1.86 & -1.86 & \STgood{+0.16} & -2.12K & -2.13K & \STbad{-0.16} & \STwhite{-0.02} & \STwhite{0.00} & \STgood{+0.46} \\
\textsf{spi} & R & -0.12 & -0.12 & \STgood{+0.90} & -9.17 & -9.04 & \STgood{+1.48} & \STwhite{-0.02} & \STwhite{0.00} & \STgood{+0.21} \\
\midrule
\rowcolor{white}
\textbf{TaiWei Average (42 designs)} & \STna & \STna & \STna & \STgood{+13.30} & \STna & \STna & \STgood{+14.52} & \STgood{+0.14} & \STwhite{0.00} & \STgood{+0.11} \\
\bottomrule
\end{tabular*}
\vspace{3pt}
\endgroup
\vspace{-.2in}
\end{table*}


\section{Results}
\label{sec:results}

\subsection{Experimental Setup and Flow Preparation}
\label{subsec:results-setup}


\textbf{Benchmarks and 3D IC flows.}
For Open3DBench~\cite{shi2026open3dbench}, we evaluate STAR-3D on all 12 built-in logic-on-logic designs that successfully complete the Open3DBench flow.
For TaiWei~\cite{jiang2026rosetta}, we implement the same 12 designs and collect 30 additional open-source designs, yielding 42 designs with approximately $10^4$--$10^6$ cells.
The additional designs span five representative categories:

\begin{itemize}

    \item {Processor cores and related subsystems (10):}
    \texttt{mediumboom}, \texttt{smallboom}, \texttt{sha3rocket},
    \texttt{loopbackniclargeboom}, \texttt{rocket},
    \texttt{rv32rocket}, \texttt{sodor5stage},
    \texttt{sodorucode}, \texttt{vexriscvfullnommunocache},
    and \texttt{tv80}.

    \item {Arithmetic, cryptographic, and multimedia datapaths (4):}
    \texttt{fpu}, \texttt{des\_perf\_opt},
    \texttt{des\_area\_opt}, and \texttt{systemcaes}.

    \item {Neural-network accelerator modules (3):}
    \texttt{nvdla\_cacc}, \texttt{nvdla\_rubik},
    and \texttt{nvdla\_bdma}.

    \item {Interconnect, memory, and peripheral controllers (7):}
    \texttt{ethernet}, \texttt{wb\_conmax}, \texttt{pci},
    \texttt{mem\_ctrl}, \texttt{usb\_funct},
    \texttt{spi}, and \texttt{vga\_lcd}.

    \item {Deep combinational logic (6):}
    \texttt{gran\_8}, \texttt{gran\_10},
    \texttt{gran\_16}, \texttt{gran\_17},
    \texttt{gran\_19}, and \texttt{gran\_21}.
\end{itemize}

These benchmarks cover diverse pipeline structures, computational datapaths, accelerator modules, control logic, and critical-path depths. The shared designs evaluate cross-flow transfer, while
the additional designs test generalization across circuit structures and scales.
Both flows use homogeneous Nangate45 libraries.

\textbf{Flow Corrections and Baseline Enhancement.}
We augment the evaluated Open3DBench flow with post-DP timing
optimization by extending OpenROAD's \texttt{repair\_timing} to
optimize both dies while preserving HBT constraints and tier
assignments. \textbf{The resulting baseline improves TNS and WNS by
40.16\% and 25.11\%, respectively, over the
original flow.} We also correct two implementation defects that
compromise flow execution and PPA evaluation: missing upper-tier inverter
models, and tier-DEF merging that fails to preserve legalized
cell positions and orientations. In TaiWei, we repair a CTS connectivity defect that can disconnect register sinks on different dies when they share the same XY coordinates. 
Table~\ref{tab:crossflow_results} therefore compares STAR-3D with corrected, timing-optimized baselines that retain their tier assignments.

\textbf{Evaluation and metrics.}
Each candidate starts from its flow's post-DP baseline.
GRT/STA guides screening, followed by DRT, parasitic extraction,
and STA for shortlisted candidates. Baselines and candidates use
matched constraints and implementation settings. Timing, power, area, and DRC are measured parasitic extraction.
For $X\in\{\mathrm{WNS},\mathrm{TNS}\}$, we report
$g_X=(X_M-X_B)/|X_B|$, where $B$ and $M$ denote the baseline
and selected candidate. Final selection maximizes $g_{\mathrm{WNS}}
+g_{\mathrm{TNS}}$ over valid routed candidates.
Power, cell-area, and DRC reductions are $(X_B-X_M)/X_B$.
Positive values indicate improvement, and means weight implementations
equally within each flow. We set the per-policy GRT attempt budget to $N = 8$ (at most $4N = 32$ attempts) on Open3DBench and $N = 4$ (at most $4N = 16$ attempts) on TaiWei, while freezing at most $K = 8$ candidates for final DRT in both flows.

\subsection{Cross-Design and Cross-Flow Results}
\label{subsec:results-transfer}
We test whether an optimizer developed on a small design set transfers to additional circuits and a different 3D flow. \textbf{AI-assisted development uses only five Open3DBench designs: \texttt{aes}, \texttt{dynamic\_node}, \texttt{ibex}, \texttt{jpeg},
and \texttt{swerv\_wrapper}.}
The four policies, search controller, and candidate-ranking rules
are then frozen and applied unchanged to the remaining seven
Open3DBench designs and all 42 TaiWei implementations.
The TaiWei port adapts the physical interface from HBT constraints
to special-via constraints. The optimizer executes without runtime
LLM calls.

Table~\ref{tab:crossflow_results} reports 54 implementations across
the two flows. Against the strengthened Open3DBench baseline,
STAR-3D improves WNS/TNS by \textbf{28.64\%/32.15\%} on average
over all 12 designs, with both metrics improving in 11.
The reported violations in \texttt{ariane133} and \texttt{bp\_be}
are eliminated. On TaiWei, mean WNS/TNS gains are
\textbf{13.30\%/14.52\%} across all 42 designs, with both metrics
improving in 30. These results demonstrate that the same
reassignment rules retain timing benefits across circuit structures
and flow-specific physical realizations.

\subsection{Comparison with Prior Timing-Driven Placement}
\label{subsec:results-prior}

\begin{table}[!t]
\vspace{-.4in}
\centering
\caption{Timing report of the reproduced timing-driven 3D placement framework of Ji et al.~\cite{ji2026integrated}, before and after applying STAR-3D to its completed placement. Gains are relative to the reproduced baseline. Green/red indicates improvement/regression.}
\label{tab:ji_reproduction_star3d}
\begingroup
\fontsize{6.35}{7.4}\selectfont
\setlength{\tabcolsep}{1.25pt}
\renewcommand{\arraystretch}{0.80}
\begin{tabular*}{\columnwidth}{@{\extracolsep{\fill}}lrrrrrr@{}}
\toprule
\rowcolor{white}
{Design} & \multicolumn{2}{c}{{Ji et al.~\cite{ji2026integrated} (ns)}} & \multicolumn{2}{c}{{+ STAR-3D (ns)}} & \multicolumn{2}{c}{{Gain (\%)}} \\
\rowcolor{white}
& {TNS} & {WNS} & {TNS} & {WNS} & {TNS} & {WNS} \\
\midrule
\textsf{aes} & -74.50 & -0.70 & -73.56 & -0.70 & \STgood{+1.27} & \STgood{+0.06} \\
\textsf{dynamic\_node} & -19.02 & -0.61 & -17.09 & -0.56 & \STgood{+10.11} & \STgood{+8.37} \\
\textsf{ibex} & -1094.42 & -1.03 & -1005.39 & -1.00 & \STgood{+8.14} & \STgood{+3.34} \\
\textsf{jpeg} & -4921.58 & -2.24 & -4470.22 & -2.08 & \STgood{+9.17} & \STgood{+7.21} \\
\textsf{bp\_fe} & -382.54 & -1.34 & -341.49 & -0.90 & \STgood{+10.73} & \STgood{+32.32} \\
\textsf{bp\_multi} & -17185.84 & -8.46 & -17102.35 & -8.31 & \STgood{+0.49} & \STgood{+1.77} \\
\textsf{swerv} & -848.01 & -1.21 & -835.81 & -1.21 & \STgood{+1.44} & \STbad{-0.00} \\
\textsf{swerv\_wrapper} & -2327.89 & -1.73 & -2221.61 & -1.77 & \STgood{+4.57} & \STbad{-2.24} \\
\textsf{ariane133} & -18698.54 & -5.14 & -18698.54 & -5.14 & \STwhite{0.00} & \STwhite{0.00} \\
\textsf{ariane136} & -45822.09 & -6.72 & -42624.44 & -5.40 & \STgood{+6.98} & \STgood{+19.69} \\
\textsf{bp} & -18984.70 & -7.28 & -18504.11 & -7.34 & \STgood{+2.53} & \STbad{-0.85} \\
\textsf{bp\_be} & -243.08 & -1.14 & -214.51 & -1.09 & \STgood{+11.76} & \STgood{+3.84} \\
\midrule
\rowcolor{white}
\multicolumn{5}{l}{{Average (12 designs)}} & \STgood{+5.60} & \STgood{+6.13} \\
\bottomrule
\end{tabular*}
\vspace{2pt}
\endgroup
\vspace{-.2in}
\end{table}

We reproduce the timing-driven 3D placement framework
of Ji et al.~\cite{ji2026integrated} and use its completed placement
as the baseline. Applying STAR-3D after DP and evaluating both
implementations with the same routed timing flow tests whether
reassignment provides additional gains after timing-driven placement.
Table~\ref{tab:ji_reproduction_star3d} shows mean WNS/TNS gains
of \textbf{6.13\%/5.60\%} across the 12 designs.
For \texttt{bp\_fe}, WNS/TNS improve by 32.32\%/10.73\%; for
\texttt{ariane136}, the gains are 19.69\%/6.98\%.
Post-DP reassignment thus complements timing-driven 3D placement
by improving tier assignments.

\subsection{Timing Behavior}
\label{subsec:results-analysis}

We compare baseline and selected-candidate STA to identify the structures that benefit from reassignment and those that limit it.

\textbf{1) Critical-stage electrical conditions and coverage.}
On Open3DBench \texttt{aes}, reassigning two cells changes
driver--receiver tier relationships and improves WNS/TNS by
45.28\%/20.72\%. On \texttt{ibex}, 16 of the 24 reassigned cells
lie on the original 36-cell critical chain; WNS/TNS improve by
33.56\%/32.14\%. These cases illustrate two useful mechanisms:
altering the electrical conditions of a local critical structure
and covering multiple stages along a critical path.

\textbf{2) Limits imposed by accumulated logic delay.}
The six TaiWei \texttt{gran} designs have 1,427--3,725 combinational
cells on their worst paths, with cell arcs contributing
98.81\%--99.33\% of data-path delay. Their selected candidates
reassign only one or two cells, and both timing metrics change by
less than 0.20\% in magnitude. The accumulated delay of these long
logic chains remains largely unchanged by such local moves.

\textbf{3) TNS improvement with residual worst paths.}
GRT parasitic estimates sometimes can fail to expose the paths that become
critical after DRT (Table~\ref{tab:grt-hidden-opportunities}).
When the eventual worst path is missed, reassignment can still
reduce TNS by improving other endpoints that violate timing after
routing. Open3DBench \texttt{bp} and TaiWei \texttt{mem\_ctrl}
illustrate this difference between aggregate and worst-path gains:
TNS improves by 62.76\% and 24.22\%, respectively, while WNS
improves by 0.04\% and 1.48\%. Their reassigned cells lie outside
the original worst paths. Endpoint coverage therefore supplies
useful timing gains even when the worst path remains a bottleneck.

\begin{table}[!b]
\centering
\vspace{-.1in}
\caption{Selected-policy removal across two flows.
F: full-policy result; A: after removing the selected policy.
All gains are baseline-relative (\%).}
\label{tab:policy_removal}
\begingroup
\fontsize{7.0}{8.2}\selectfont
\setlength{\tabcolsep}{2.25pt}
\renewcommand{\arraystretch}{0.8}
\setlength{\STtablewidth}{\dimexpr\columnwidth-12\tabcolsep-5\arrayrulewidth\relax}

\begin{tabular}{@{}
>{\raggedright\arraybackslash}p{0.140\STtablewidth}|
>{\centering\arraybackslash}p{0.080\STtablewidth}|
>{\centering\arraybackslash}p{0.195\STtablewidth}|
>{\centering\arraybackslash}p{0.195\STtablewidth}|
>{\centering\arraybackslash}p{0.195\STtablewidth}|
>{\centering\arraybackslash}p{0.195\STtablewidth}@{}}
\toprule
\multirow{2}{*}{Remove} &
\multirow{2}{*}{$n$}
& \multicolumn{2}{c|}{WNS gain}
& \multicolumn{2}{c}{TNS gain} \\
& & {F} & {A}
& {F} & {A} \\
\midrule

\textbf{J} & 16
& \STgood{+5.22} & \STgood{+3.79}
& \STgood{+2.62} & \STbad{-0.01} \\

\textbf{I} & 10
& \STgood{+9.07} & \STgood{+4.89}
& \STgood{+11.19} & \STgood{+6.75} \\

\textbf{C} & 11
& \STgood{+34.01} & \STgood{+12.35}
& \STgood{+33.67} & \STgood{+21.55} \\

\textbf{R} & 17
& \STgood{+22.34} & \STgood{+0.59}
& \STgood{+30.28} & \STbad{-4.90} \\

\midrule
\rowcolor{STgroup}
\textbf{All} & 54
& \STgood{+16.99} & \STgood{+4.89}
& \STgood{+18.82} & \STgood{+4.44} \\
\bottomrule
\end{tabular}

\endgroup
\vspace{-.7in}
\end{table}

\subsection{Timing Opportunities Hidden by GRT Estimates}
\label{sec:grt-hidden-opportunities}

We evaluate the same baseline--candidate pairs at GRT and after DRT to determine whether early timing estimates reveal the final reassignment opportunities. Table~\ref{tab:grt-hidden-opportunities} shows two recurring discrepancies in eight TaiWei designs.

\textbf{Type I: hidden violations.}
Both the baseline and ours at the GRT stage report zero GRT WNS/TNS, yet the
routed baseline violates timing. For \texttt{usb\_funct},
post-DRT WNS/TNS improve from $-1.07/-9.12$\,ns to
$-0.03/-0.22$\,ns, yielding gains of $97.17\%/97.61\%$
that the GRT metrics do not reveal.

\textbf{Type II: inconsistent gains.}
GRT and DRT can disagree on gain magnitude or direction.
For \texttt{jpeg}, GRT WNS/TNS gains are below $0.01\%$ each,
versus $29.03\%/35.61\%$ after DRT.
For \texttt{tv80}, they change from $-1.29\%/-1.49\%$
to $2.44\%/2.04\%$, reversing both improvement directions.
Other TaiWei designs exhibiting Type II discrepancies include
\texttt{ibex}, \texttt{cacc}, \texttt{des\_perf\_opt},
\texttt{ethernet}, \texttt{swerv\_wrapper}, \texttt{vga\_lcd},
\texttt{sodor5stage}, \texttt{systemcaes}, \texttt{bp\_fe},
\texttt{swerv}, \texttt{ariane133}, \texttt{ariane136},
and \texttt{bp\_be}.
These cases motivate preserving post-DP reassignment opportunities
and verifying their benefits after DRT and parasitic extraction.

\begin{table}[!t]
\vspace{-.4in}
  \centering
  \caption{GRT and post-DRT timing for the same baseline--candidate pairs in eight TaiWei designs. I: hidden violations; II: inconsistent gains.}
  \label{tab:grt-hidden-opportunities}
  \begingroup
  \fontsize{6}{7}\selectfont
  \renewcommand{\arraystretch}{0.66}

  \begin{tabular*}{\columnwidth}
    {@{\extracolsep{\fill}}ccrrrrrr@{}}
    \toprule
    \multirow{2}{*}{\textbf{Design}} &
    \multirow{2}{*}{\textbf{Metric}} &
    \multicolumn{2}{c}{\textbf{GRT (ns)}} &
    \multicolumn{2}{c}{\textbf{DRT (ns)}} &
    \multicolumn{2}{c}{\textbf{Gain (\%)}} \\

    \cmidrule(lr){3-4}
    \cmidrule(lr){5-6}
    \cmidrule(lr){7-8}

    & &
    \multicolumn{1}{c}{Baseline} &
    \multicolumn{1}{c}{Ours} &
    \multicolumn{1}{c}{Baseline} &
    \multicolumn{1}{c}{Ours} &
    \multicolumn{1}{c}{GRT} &
    \multicolumn{1}{c}{DRT} \\
    \midrule

    \multirow{2}{*}{aes (I)}
      & WNS & 0.00 & 0.00 & -0.07 & -0.05
      & -- & 22.93 \\
      & TNS & 0.00 & 0.00 & -2.25 & -1.46
      & -- & 34.98 \\

    \addlinespace[2pt]
    \multirow{2}{*}{mem\_ctrl (I)}
      & WNS & 0.00 & 0.00 & -0.09 & -0.08
      & -- & 1.48 \\
      & TNS & 0.00 & 0.00 & -3.16 & -2.40
      & -- & 24.22 \\

    \addlinespace[2pt]
    \multirow{2}{*}{usb\_funct (I)}
      & WNS & 0.00 & 0.00 & -1.07 & -0.03
      & -- & 97.17 \\
      & TNS & 0.00 & 0.00 & -9.12 & -0.22
      & -- & 97.61 \\

    \addlinespace[2pt]
    \multirow{2}{*}{bdma (I)}
      & WNS & 0.00 & 0.00 & -0.16 & -0.05
      & -- & 66.36 \\
      & TNS & 0.00 & 0.00 & -28.60 & -4.52
      & -- & 84.21 \\

    \midrule

    \multirow{2}{*}{tv80 (II)}
      & WNS & -0.11 & -0.11 & -0.22 & -0.22
      & -1.29 & 2.44 \\
      & TNS & -11.57 & -11.74 & -34.82 & -34.11
      & -1.49 & 2.04 \\

    \addlinespace[2pt]
    \multirow{2}{*}{jpeg (II)}
      & WNS & -3.07 & -3.07 & -25.08 & -17.80
      & 0.00 & 29.03 \\
      & TNS & -8.58k & -8.58k & -74.55k & -48.00k
      & 0.01 & 35.61 \\

    \addlinespace[2pt]
    \multirow{2}{*}{pci (II)}
      & WNS & -0.52 & -0.52 & -1.95 & -0.84
      & 0.00 & 56.85 \\
      & TNS & -64.73 & -64.73 & -620.06 & -228.46
      & 0.00 & 63.15 \\

    \addlinespace[2pt]
    \multirow{2}{*}{rubik (II)}
      & WNS & -1.23 & -1.23 & -11.45 & -7.70
      & 0.00 & 32.78 \\
      & TNS & -1.53k & -1.53k & -20.36k & -12.24k
      & 0.00 & 39.90 \\

    \bottomrule
  \end{tabular*}

  \endgroup
  \vspace{-.2in}
\end{table}

\subsection{Selected-Policy Contributions}
\label{subsec:results-policy-removal}

We assess policy contributions by removing the selected policy's candidates from each fixed DRT candidate pool and rerun the STAR-3D with
the same objective. The full portfolio supplies the reference result. Across the 54 implementations, the selected candidates come from joint assignment, interaction, coverage, and repair in
16, 10, 11, and 17 cases, respectively.
Table~\ref{tab:policy_removal} gives two design-level comparisons.
Removing coverage candidates from TaiWei \texttt{ibex} changes
WNS/TNS gains from 28.22\%/27.50\% to $-14.46\%/11.55\%$.
Removing interaction candidates from TaiWei \texttt{jpeg} reduces
the gains from 29.03\%/35.61\% to 5.76\%/6.36\%.
These cases show that coverage and interaction supply useful
candidates beyond those provided by the other policies in the
evaluated portfolio.

\subsection{Runtime and Physical Overhead}
\label{subsec:results-runtime}

\begin{figure}[!b]
\vspace{-.10in}
\centering
\includegraphics[width=0.46\textwidth]{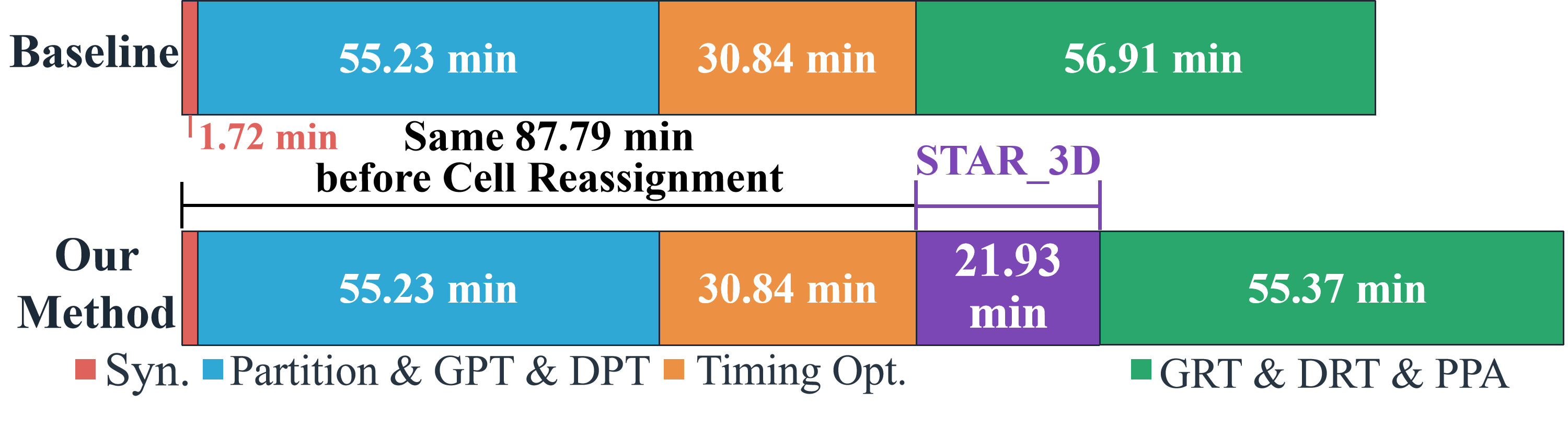}
\caption{Averaged runtime comparison across all 54 implementations. Note that the baseline already includes post-DP timing optimization.}
\label{fig:runtime}
\vspace{-.7in}
\end{figure}

Across all 54 designs, the reassignment stage averages 21.93 minutes, raising total flow runtime from 144.70 to 165.09 minutes (+14.09\%; Fig.~\ref{fig:runtime}). Meanwhile, physical impact is negligible (Table~\ref{tab:crossflow_results}): TaiWei preserves cell area in all 42 designs with mean reductions of 0.14\% in power and 0.11\% in DRC, whereas Open3DBench incurs mean increases of only 0.17\% in power, 0.08\% in area, and 0.34\% in DRC.

\vspace{-.1in}
\section*{Content Generated by AI}
GPT-5.6 Sol and GPT-6.1 Sol (xhigh) were used to assist with offline agentic algorithm discovery, optimizer code generation, and manuscript language polishing. All physical-design flows, routing runs, and reported EDA/PPA measurements were executed and verified directly using native EDA tools.
\clearpage
\bibliographystyle{IEEEtran}
\bibliography{references}
\end{document}